\documentclass[aps,prl,reprint,superscriptaddress,amsmath,amssymb,floatfix]{revtex4-2}
\usepackage{graphicx}
\usepackage{bm}
\usepackage{amsthm}
\usepackage[colorlinks=true,linkcolor=blue,citecolor=blue,urlcolor=blue]{hyperref}
\usepackage{xcolor}

\newtheorem{proposition}{Proposition}

\newcommand{\G}{\mathcal{G}}
\newcommand{\ket}[1]{|#1\rangle}

\newcommand{\csa}{\mathsf a}
\newcommand{\bb}{\mathsf b}
\newcommand{\cc}{\mathsf c}

\begin{document}

\title{Order by interference in the strong-Ising triangular antiferromagnet}

\author{Zhihao Shen}
\affiliation{School of Advanced Materials, Peking University Shenzhen Graduate School, Shenzhen, Guangdong 518055, China}
\affiliation{Yangtze Delta Industrial Innovation Center of Quantum Science and Technology, Suzhou, Jiangsu 215000, China}
\author{Tianhao Zhang}
\affiliation{School of Advanced Materials, Peking University Shenzhen Graduate School, Shenzhen, Guangdong 518055, China}
\author{Zirui Lou}
\affiliation{School of Advanced Materials, Peking University Shenzhen Graduate School, Shenzhen, Guangdong 518055, China}
\author{Feng Pan}
\email{panfeng@pkusz.edu.cn}
\affiliation{School of Advanced Materials, Peking University Shenzhen Graduate School, Shenzhen, Guangdong 518055, China}

\date{\today}

\begin{abstract}
Quantum fluctuations in frustrated magnets usually select order by disorder, an energetic competition that is settled only perturbatively or numerically. We show that in the strong-Ising triangular XXZ antiferromagnet, a transverse field $\Gamma$ and an XY exchange $J_\perp$ generate competing constrained moves whose amplitudes cancel exactly at $\Gamma=3J_\perp$ on six partially disordered product states. At this order-by-interference point we prove that, on every periodic three-sublattice cluster whose period vectors are all longer than three lattice spacings, the first-order ground space is exactly sixfold and is spanned by these six states alone, which form a single orbit of three-sublattice symmetry breaking. The same interference yields an exact line of threefold ground states near the saturation field, demonstrating that the mechanism is not tied to a single point.
\end{abstract}

\maketitle

\emph{Introduction.}---%
The triangular-lattice Ising antiferromagnet has an extensively degenerate ground-state manifold~\cite{Wannier1950}, which, when driven by a transverse field, provides the simplest setting to ask how quantum fluctuations select a state from such a manifold.
The simplest quantum perturbations acting on this manifold are a transverse field $\Gamma$, which flips single spins, and an XY exchange $J_\perp$, which exchanges antiparallel neighbors and promotes the model to an easy-axis XXZ antiferromagnet.
These perturbations lift the degeneracy through order by disorder~\cite{Villain1980,Shender1982,Henley1989}: fluctuations lower the energy of some classical configurations more than others, and those with the largest gain are selected.
The field alone selects three-sublattice order~\cite{MoessnerSondhiChandra2000,MoessnerSondhi2001,IsakovMoessner2003}, the exchange alone selects a supersolid~\cite{Heidarian2005,Wessel2005,Melko2005,Wang2009}, and the phase diagram with both has been mapped by Yamamoto \emph{et al.}~\cite{Yamamoto2019}.
In each case the selection is an energetic competition, resolved by perturbation theory or simulation, and the selected state is a classical configuration dressed by fluctuations rather than an eigenstate; even where order by disorder has been made rigorous, the proof compares fluctuation spectra~\cite{Biskup2004}. This leaves a sharper question: can fluctuations select an ordered state exactly, with the selected states as exact eigenstates and no other state degenerate with them?

Exact eigenstates can also arise from a different origin: destructive interference. When distinct processes connect the same configurations, their amplitudes add with signs and can cancel exactly.
Such cancellations localize particles in flat bands~\cite{Leykam2018} and cage many-body states in kinetically constrained models~\cite{JonayPollmann2026,TanHuang2025}, but there they produce localized or excited eigenstates rather than an ordered ground state.
For interference to select order, three conditions must hold: (i) the cancellation must make a symmetry-broken state an exact eigenstate; (ii) it must be local, so that the Hamiltonian is frustration free and this state is a ground state; and (iii) no other state may satisfy all cancellation conditions, so that the ground space is a single symmetry orbit. We call such a point an order-by-interference (OBI) point.
Existing exact constructions meet only part of this list. Factorizing fields give exact product ground states in unfrustrated magnets~\cite{Kurmann1982,Giampaolo2008,Rossignoli2009}, and a local cancellation in a one-dimensional Rydberg chain gives an exact product eigenstate but does not lift a macroscopic degeneracy~\cite{Jiang2026}. Rokhsar--Kivelson points and triangle-based kagome models are frustration free but macroscopically degenerate~\cite{RK1988,MoessnerSondhiChandra2001,Changlani2018,PalleBenton2021}.

Here we show that the strong-Ising triangular antiferromagnet hosts such a point. At first order, the field and the exchange act only within the Ising manifold, as single-spin flips and two-spin exchanges that are allowed only when the result stays in it.
At $\Gamma=3J_\perp$ the two kinds of moves cancel exactly on partially disordered (PD) product states, the caricature of the field-selected order, in which two sublattices are polarized oppositely and the third points along the field.
The cancellation is a counting identity: a polarized spin can be turned over either by one flip, with amplitude $-\Gamma/2$, or by an exchange with any of its three neighbors on the third sublattice, with amplitude $+J_\perp/2$ each.
The projected Hamiltonian is then frustration free, and we prove that the six PD states span its entire ground space on every periodic three-sublattice cluster whose period vectors are all longer than three lattice spacings, so that the degeneracy is exactly that required by three-sublattice symmetry breaking.
Reversing the sign of $J_\perp$ leaves the magnitude of every matrix element unchanged but destroys the cancellation, so the selection is fixed by phase rather than by energy.
On finite clusters the exact point is connected to the transverse-field regime without level crossings, and beyond first order the six states acquire only an $O(J_\perp/J_z)$ canting and a splitting that vanishes exponentially with system size.
The same counting yields a second line of exact ground states near the saturation field, so the mechanism is not tied to a single point.

\emph{Model and projection.}---%
We consider spin-$\frac12$ operators $\mathbf S=\bm\sigma/2$ on the triangular lattice,
\begin{equation}
H=J_z\sum_{\langle ij\rangle}S^z_iS^z_j-\Gamma\sum_iS^x_i+J_\perp\sum_{\langle ij\rangle}\big(S^x_iS^x_j+S^y_iS^y_j\big),
\label{eq:H}
\end{equation}
with $J_z>0$, $\Gamma,J_\perp>0$, and $\Gamma,J_\perp\ll J_z$. The sign of $\Gamma$ can be reversed by a rotation about the $z$ axis, but that of $J_\perp$ cannot. The Ising term is minimized by the configurations with exactly one parallel (frustrated) bond on every triangle; we call this manifold $\G_N$, of dimension $D_N\sim e^{0.323N}$~\cite{Wannier1950}, and write $P_0$ for its projector. To leading order in $\Gamma/J_z$ and $J_\perp/J_z$, the low-energy physics is governed by $P_0HP_0$, which up to a constant is
\begin{equation}
H_1=\Gamma A+J_\perp B,\qquad A=-\tfrac12\sum_iX_i,\quad B=\tfrac12\sum_{\langle ij\rangle}E_{ij},
\label{eq:H1}
\end{equation}
where $X_i=P_0\sigma^x_iP_0$ represents a constrained flip, turning spin $i$ provided that the resulting state stays in $\G_N$, and $E_{ij}=P_0(S^+_iS^-_j+\text{h.c.})P_0$ exchanges an antiparallel pair under the same condition. In the configuration basis both have matrix elements $0$ or $1$; consequently, every off-diagonal element of $A$ equals $-\frac12$ and every one of $B$ equals $+\frac12$.
Each configuration of $\G_N$ and its global spin flip correspond to a single dimer covering of the dual honeycomb lattice, placing a dimer on each frustrated bond~\cite{MoessnerSondhi2001}. In this language $X_i$ resonates the hexagon around site $i$, and $E_{ij}$ resonates the ten-site loop encircling the two adjacent hexagons corresponding to sites $i$ and $j$. With $\Gamma$ alone, $H_1$ thus maps onto the purely kinetic honeycomb quantum dimer model, which lies in the plaquette phase~\cite{MoessnerSondhiChandra2001}. Because both $X_i$ and $E_{ij}$ are strictly off-diagonal in the configuration basis, $H_1$ contains no potential energy that could favor one configuration over another.
With no potential energy, the selection of the ground state must arise entirely from how amplitudes combine. A single-spin flip enters with amplitude $-\Gamma/2$, while an exchange enters with $+J_\perp/2$. Thus, when a flip and an exchange lead to the same configuration, their contributions carry opposite signs and can cancel exactly; for $J_\perp<0$ they would instead add.

We now show that at $\Gamma=3J_\perp$ this cancellation determines the entire ground space of $H_1$, which is spanned by the PD states. Our exact statements therefore concern periodic clusters. Labeling the sites of the triangular lattice by $\mathbb Z^2$, we identify sites that differ by a vector of the period lattice $\Lambda=\{m\mathbf L_1+n\mathbf L_2:\,m,n\in\mathbb Z\}$; the cluster $\mathbb Z^2/\Lambda$ then has $N=|\det(\mathbf L_1,\mathbf L_2)|$ sites. The triangular lattice splits into three sublattices, or colors, $\csa$, $\bb$, $\cc$, such that every triangle contains one site of each. We impose two conditions: (K) translations by $\Lambda$ preserve the three-sublattice coloring, so that the coloring, and hence the PD states, are well defined on the cluster; and (G) every nonzero vector of $\Lambda$ is longer than three lattice spacings.
Every local step below depends only on a triangle $t$ and its nine neighboring sites. Condition (G) holds if and only if every triangle together with its nine neighboring sites occupies twelve distinct sites of the cluster, since the difference vectors within this twelve-site neighborhood are exactly the 36 lattice vectors of length at most $3$~\cite[Sec.~S1 and Fig.~S1]{SM}. Every local calculation around a triangle below, including the cancellation, is therefore identical to that on the infinite lattice.
Infinitely many clusters satisfy (K) and (G), among them the $\sqrt{12}\times\sqrt{12}$, $\sqrt{21}\times\sqrt{21}$, and $\sqrt{27}\times\sqrt{27}$ clusters used below; clusters that violate (G) are discussed in Sec.~S1 of the SM~\cite{SM}.

\begin{figure*}[t]
\includegraphics[width=\textwidth]{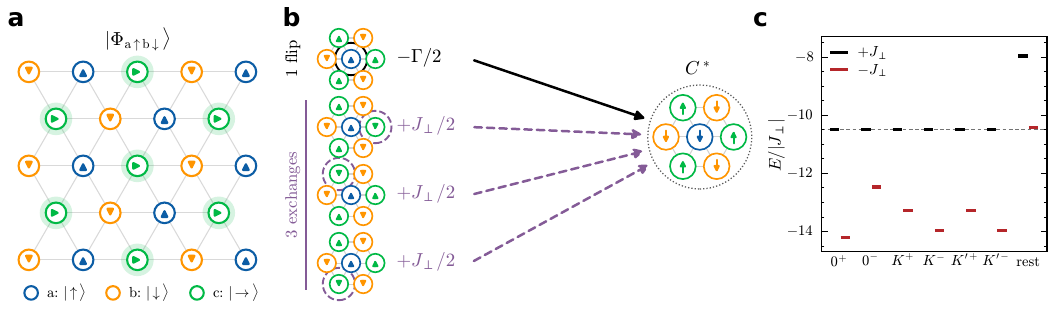}
\caption{Interference at $\Gamma=3J_\perp$. (a) The PD state $\ket{\Phi_{\csa\uparrow\bb\downarrow}}$: $\csa$ spins up, $\bb$ spins down, and $\cc$ spins along the transverse field; the shaded $\cc$ sublattice is free. (b) The four processes that take the PD state out of its support at an $\csa$ site $a_i$ (center), all ending on the same configuration $C^\ast$, in which $a_i$ is down and its three $\cc$ neighbors are up: a flip of $a_i$, with matrix element $-\Gamma/2$, and an exchange of $a_i$ with one of its $\cc$ neighbors that was down, with $+J_\perp/2$. Their amplitudes add to $(3J_\perp-\Gamma)/2$. (c) Sign test on the $\sqrt{21}\times\sqrt{21}$ cluster at $\Gamma=3|J_\perp|$: lowest level of $H_1$ in each sector of momentum ($\mathbf q=0$, $\mathbf K$, $\mathbf K'$) and global-flip parity ($\pm$), and the lowest level of all other sectors (rest), for $+J_\perp$ (black) and $-J_\perp$ (red). The dashed line marks the PD energy $-\frac N2|J_\perp|$, which is the same for both signs.}
\label{fig:pd}
\end{figure*}

\emph{Interference point.}---%
Consider the partially disordered state of Fig.~\ref{fig:pd}(a), in which all $\csa$ spins are up, all $\bb$ spins are down, and all $\cc$ spins point along the field,
\begin{equation}
\begin{split}
\ket{\Phi_{\csa\uparrow\bb\downarrow}}&=\textstyle\bigotimes_{\csa}\ket\uparrow\bigotimes_{\bb}\ket\downarrow\bigotimes_{\cc}\ket\to ,\\
\ket\to&=(\ket\uparrow+\ket\downarrow)/\sqrt2 .
\end{split}
\label{eq:pd}
\end{equation}
Every triangle contains one up $\csa$ spin and one down $\bb$ spin, so it keeps exactly one frustrated bond whether its $\cc$ spin is up or down. The $\cc$ sublattice, shaded in Fig.~\ref{fig:pd}(a), is therefore free: all $2^{N/3}$ configurations obtained by setting the $\cc$ spins up or down lie in $\G_N$, and $\ket\Phi$ is their equal-weight superposition. The free sublattice can be chosen in three ways and the up sublattice among the other two in two, giving six PD states, the degeneracy expected from three-sublattice order. They are related by symmetry, so it suffices to consider the one in Eq.~\eqref{eq:pd}.

\begin{proposition}
\label{prop:pd}
Under (K), the PD states are eigenstates of $H_1$ if and only if $\Gamma=3J_\perp$, and then their eigenvalue is $-NJ_\perp/2$.
\end{proposition}

The eigenvalue originates entirely from the free sublattice. The six neighbors of a $\cc$ site alternate between up $\csa$ and down $\bb$ spins, so every $\cc$ spin is flippable in every configuration of $\ket\Phi$, and a flip leaves $\ket\to$ unchanged. Flipping the $N/3$ $\cc$ spins therefore returns $\ket\Phi$ to itself and contributes an energy $-N\Gamma/6$, which evaluates to $-NJ_\perp/2$ at $\Gamma=3J_\perp$.
Every other term of $H_1$ takes $\ket\Phi$ out of its support, because it turns an $\csa$ spin down or a $\bb$ spin up: a flip of an $\csa$ or $\bb$ spin, or an exchange of an $\csa$ or $\bb$ spin with a neighboring $\cc$ spin. For $\ket\Phi$ to be an eigenstate, the amplitudes these terms send to each configuration outside the support must cancel.
Turning an $\csa$ spin $a_i$ down leaves every triangle in $\G_N$ only if its three $\cc$ neighbors are all up, so all leakage of this kind lands on configurations $C^\ast$ in which $a_i$ is down and its three $\cc$ neighbors are up [Fig.~\ref{fig:pd}(b)]. Each $C^\ast$ is reached from four configurations of $\ket\Phi$, which have equal weights in $\ket\Phi$: by a flip of $a_i$, and by exchanges of $a_i$ with each of its three $\cc$ neighbors. Leakage that turns a $\bb$ spin up is analogous.
The amplitude reaching each $C^\ast$ is therefore $(3J_\perp-\Gamma)/2$ times that of the starting configurations, which vanishes if and only if $\Gamma=3J_\perp$; together with the eigenvalue found above, this proves Proposition~\ref{prop:pd}. The factor 3 counts the $\cc$ neighbors of $a_i$; its three $\bb$ neighbors cannot exchange with it without leaving $\G_N$.
Physically, this exact cancellation reveals that the $\csa$ and $\bb$ spins are actually free to move: they can be flipped or exchanged whenever their three $\cc$ neighbors satisfy the local constraint, and $H_1$ contains no potential energy that would penalize such moves. They stay polarized only because the amplitudes of these paths cancel each other. This is precisely the sense in which order by interference selects the order.
In the classical picture, the $\csa$ spins stay along the $z$ axis when the transverse field balances the exchange field of their three $\cc$ neighbors~\cite{Yamamoto2019}; the quantum condition is twice as large because it balances the amplitudes of constrained moves rather than fields.

\emph{Phase, not energy.}---%
A sharp test separates interference from energetics: reverse the sign of $J_\perp$.
Every process keeps the magnitude of its amplitude, and every PD state keeps its energy $-N|J_\perp|/2$, because the exchanges have zero expectation value in it; a comparison of variational energies or a count of available moves cannot tell the two signs apart.
Yet the spectrum changes qualitatively [Fig.~\ref{fig:pd}(c)]. For $+J_\perp$ the lowest levels are exactly degenerate and lie one each in six distinct symmetry sectors. These sectors are labeled by the crystal momentum $\mathbf q=0$, $\mathbf K$, $\mathbf K'$ and by the parity $\pm$ under the global spin flip. For $-J_\perp$ the states remain in these same sectors, but they are no longer degenerate, spreading over $1.7|J_\perp|$, and all fall below the PD energy, so the PD states are neither eigenstates nor ground states.
Without the field, the sign of $J_\perp$ could be absorbed into the signs of the configurations by a gauge transformation~\cite{Wang2009}. With both terms present this is impossible: two flips and one exchange close a loop of three configurations, and the product of their amplitudes, $(-\frac32)^2(\pm\frac12)$ in units of $|J_\perp|$, changes sign with $J_\perp$ but not under any change of the signs of the configurations~\cite{SM}.
In order by disorder, fluctuations select the configurations around which they lower the energy most; here they select the states that they cannot leave, and which states these are is fixed by a phase.

\begin{figure*}[t]
\includegraphics[width=\textwidth]{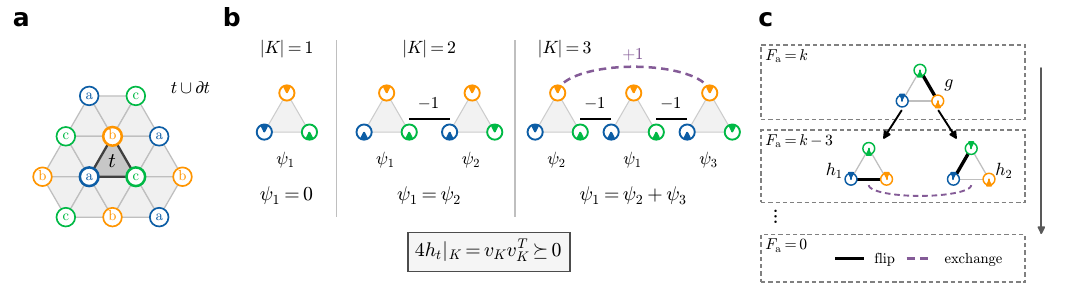}
\caption{Frustration-free structure at $\Gamma=3J_\perp$. (a) A triangle $t$ (dark) and its nine neighboring sites, labeled by sublattice. Whether a flip or an exchange within $t$ is allowed is decided within these twelve sites. (b) The three kinds of blocks: the configurations of $t$ compatible with fixed spins on the nine neighbors, linked by flips (matrix element $-1$ in $4h_t$) and, for three configurations, by an exchange ($+1$). On each block $4h_t=v_Kv_K^T$, and a ground state must satisfy the condition shown below it. (c) Descent. In a triangle whose frustrated bond (bold) joins a $\bb$ and a $\cc$ site, the other configurations $h_1$, $h_2$ of the block of $g$ have three fewer such bonds, so the block condition fixes $\psi(g)$ by amplitudes one level down, until the layer $F_\csa=0$.}
\label{fig:local}
\end{figure*}

\emph{Frustration freeness.}---%
Only at $\Gamma=3J_\perp$ can $H_1$ be written as a sum of identical triangle terms. A site belongs to six triangles and a bond to only two, so summing one triangle term over all $2N$ triangles automatically weights flips three times more than exchanges:
\begin{equation}
\frac{H_1}{J_\perp}+\frac N2=\sum_th_t,\qquad h_t=\tfrac14-\tfrac14\textstyle\sum_{i\in t}X_i+\tfrac14\sum_{\langle ij\rangle\subset t}E_{ij}.
\label{eq:ht}
\end{equation}
Each $h_t$ moves only the three spins of $t$, and whether these moves are allowed depends on the sites around $t$ [Fig.~\ref{fig:local}(a)]. With these surrounding spins fixed, only one, two, or three arrangements of the spins of $t$ keep the configuration in $\G_N$; they form a block. The same spins on $t$ can belong to blocks of different sizes in different surroundings [Fig.~\ref{fig:local}(b)]. The operator $h_t$ connects only arrangements within a block, where $4h_t$ has $1$ on the diagonal, $-1$ between arrangements related by a flip, and $+1$ between arrangements related by an exchange. In all three cases this matrix equals $v_Kv_K^T$, with $v_K=(1)$, $(1,-1)$, or $(1,-1,-1)$, so it has no negative eigenvalue. Wherever $t$ can move, its lowest eigenvalue is exactly $0$.
On every block a PD state either vanishes or has equal amplitudes on a flip-related pair, so $h_t\ket\Phi=0$ for every $t$. Summing over triangles, Eq.~\eqref{eq:ht} gives $(H_1/J_\perp+N/2)\ket\Phi=0$, the eigenvalue of Proposition~\ref{prop:pd}. Since every $h_t$ is nonnegative, no state lies lower, so the PD states are ground states of $H_1$. $H_1$ is thus frustration free: its ground states minimize every triangle term at once, even though every triangle keeps its frustrated bond.
Conversely, a state is a ground state if and only if it is annihilated by every $h_t$, that is, if $v_K\cdot\psi=0$ on every block. For the three block shapes these block conditions read
\begin{equation}
\psi_1=0,\qquad \psi_1=\psi_2,\qquad \psi_1=\psi_2+\psi_3 .
\label{eq:constraints}
\end{equation}
That is [Fig.~\ref{fig:local}(b)], a frozen triangle carries no weight, two arrangements related by a flip carry equal weight, and a pivot, the arrangement that reaches the other two by flips, carries the sum of the weights of its two flip partners.

\emph{No other ground states.}---%
Frustration freeness guarantees that the PD states are ground states, but it does not prove they are unique. Could there be others? For instance, a state containing domain walls between different PD states, or one built from local configurations far from any PD state, might also satisfy the block conditions on every triangle. The answer is no: on every cluster satisfying (K) and (G),
\begin{equation}
\ker\sum_th_t=\operatorname{span}\{\Phi_1,\dots,\Phi_6\},
\label{eq:main}
\end{equation}
so that at $\Gamma=3J_\perp$ the ground space of $H_1$ is exactly sixfold~\cite{SM}.
The core of the proof is to read the block conditions as a recursion. Let $F_\csa(g)$ count the frustrated $\bb$--$\cc$ bonds of a configuration $g$. If $F_\csa>0$, $g$ has at least one such bond, and either triangle on it has this as its only frustrated bond. In the block of that triangle every other arrangement has $F_\csa$ lower by exactly three, because flipping a spin moves three frustrated bonds from one kind to another; flipping the $\bb$ spin, for instance, removes the three frustrated bonds to its neighbors [Fig.~\ref{fig:local}(c)]. The block condition therefore expresses $\psi_g$ through amplitudes one level down, and at $F_\csa=1$ or $2$ the block contains $g$ alone, so $\psi_g=0$. The recursion does not make amplitudes vanish but fixes them level by level, so a ground state is determined by its values on the bottom layer $F_\csa=0$, where all $\bb$ spins point one way, all $\cc$ spins the other, and the $\csa$ spins are arbitrary. There the remaining conditions make the amplitude depend only on whether the up $\csa$ spins form the empty set, the full set, or neither, for each orientation of $\bb$ and $\cc$: six free amplitudes, filled exactly by the six PD states.
This argument cannot be made purely local. One might hope that every configuration outside the PD support contains a frozen triangle, forcing its amplitude to vanish immediately. However, this fails: the first instance of an ``everywhere-movable'' configuration, in which every triangle can move, appears at $N=30$~\cite{SM}.
Independently of the above proof, exact rank computations on finite clusters satisfying (K) and (G) all yield a strictly sixfold ground space~\cite{SM}.
These states are related by translations, which permute the sublattices, and by the global spin flip; they form a single symmetry orbit. Their symmetric combinations occupy one each of the six momentum--parity sectors $0^\pm$, $K^\pm$, and $K'^\pm$, where $\pm$ denotes the parity under the global flip. The ground space thus contains nothing beyond what three-sublattice symmetry breaking requires: condition (iii) holds, and $\Gamma=3J_\perp$ is an order-by-interference point.

\begin{figure}[t]
\includegraphics[width=\columnwidth]{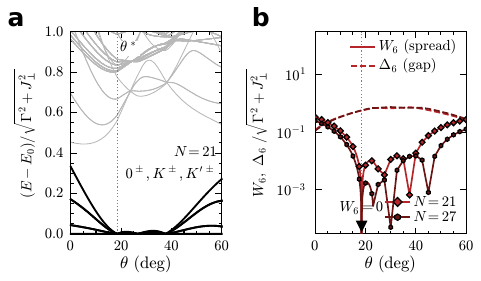}
\caption{Detuning the interference, with $\Gamma\propto\cos\theta$ and $J_\perp\propto\sin\theta$; the dotted line marks $\theta^\ast=\arctan\frac13$. (a) Three lowest levels of $H_1$ in every sector of momentum and global-flip parity on the $\sqrt{21}$ cluster, measured from the ground state; black, the lowest level in each of the sectors $0^\pm$, $K^\pm$, $K'^\pm$; the $K$ and $K'$ levels coincide by symmetry, so the six levels appear as four curves, the lowest on the axis. (b) Spread $W_6$ of these six levels (solid, symbols) and gap $\Delta_6$ above them (dashed) for $N=21$ and $27$, both in units of $\sqrt{\Gamma^2+J_\perp^2}$. $W_6$ vanishes exactly at $\theta^\ast$ (triangle), below the logarithmic scale.}
\label{fig:clusters}
\end{figure}

\emph{Detuning and the full model.}---%
Away from the interference point, each $C^\ast$ again receives an amplitude $(3J_\perp-\Gamma)/2$, and the six levels split. Writing $\Gamma\propto\cos\theta$ and $J_\perp\propto\sin\theta$, so that the interference point is at $\tan\theta^\ast=\frac13$, the lowest levels of $H_1$ on the $\sqrt{21}$ cluster stay in the sectors $0^\pm$, $K^\pm$, $K'^\pm$ from the pure-field limit $\theta=0$ up to $\theta=\pi/3$, separated from the rest of the spectrum by a gap $\Delta_6$ [Fig.~\ref{fig:clusters}(a)].
On both the $\sqrt{21}$ and $\sqrt{27}$ clusters, $\Delta_6\gtrsim0.1$ along the whole path from $\theta=0$ to $\theta^\ast$ [Fig.~\ref{fig:clusters}(b)]. On these clusters the exact ground space at $\theta^\ast$ is thus connected without a level crossing to the low-energy states of the field alone, which select three-sublattice order~\cite{MoessnerSondhi2001}. This suggests that OBD and OBI select the same order, with $\theta^\ast$ the point where the selection becomes exact; extending this to larger systems would require a gap bound.
At $\theta^\ast$ itself, $\Delta_6$ lies between $0.47$ and $0.62$ on all seventeen clusters with $N\le36$ that satisfy (K) and (G); on the compact clusters whose shortest period vector is at least $\sqrt{21}$, it lies between $0.56$ and $0.60$ and does not decrease with $N$~\cite{SM}.

\begin{figure}[t]
\includegraphics[width=\columnwidth]{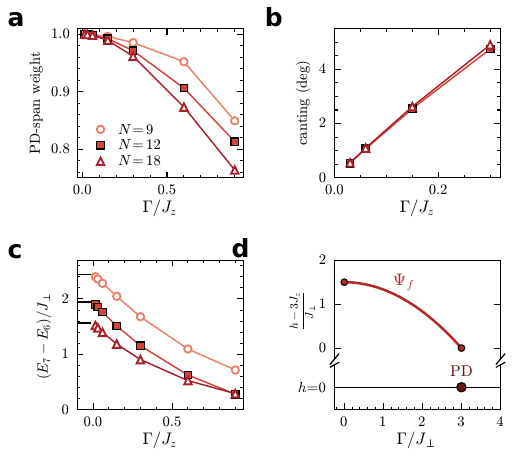}
\caption{Beyond first order and beyond the zero-field point. (a)--(c) Full Hamiltonian, Eq.~\eqref{eq:H}, along $\Gamma=3J_\perp$ for $N=9$ ($3\times3$), $12$ ($\sqrt{12}\times\sqrt{12}$), and $18$ ($3\times6$). (a) Weight of the ground state in the span of the six PD states. (b) Tilt of the $\csa$ moments from the $z$ axis in the symmetry-broken state obtained by projecting a PD state onto the six lowest levels. (c) Gap between the seventh and sixth levels; bars at the left mark the first-order values. The $3\times3$ and $3\times6$ clusters (open symbols) violate (G) but have a sixfold first-order ground space numerically~\cite{SM}. (d) Exact ground states of $H_1$ in the plane of $\Gamma/J_\perp$ and the longitudinal field: the PD point at $h=0$, $\Gamma=3J_\perp$ (lower), and the line of Eq.~\eqref{eq:satline} near saturation, along which the three states $\Psi_f$ are exact (upper).}
\label{fig:beyond}
\end{figure}

Beyond first order, while the exact statements no longer apply, the sixfold structure survives. At second order in $J_\perp/J_z$, virtual excursions outside $\G_N$ induce a uniform energy shift $-\frac{19}{48}NJ_\perp^2/J_z$ for all six states. The splitting among them arises solely from quantum tunneling between neighboring PD states, with an amplitude that decays exponentially with system size $N$~\cite{SM}. Exact diagonalization of the full Hamiltonian, Eq.~\eqref{eq:H}, along $\Gamma=3J_\perp$ bears this out: on the $\sqrt{12}$ cluster the ground state keeps $97\%$ of its weight in the span of the six PD states at $\Gamma=0.3J_z$ [Fig.~\ref{fig:beyond}(a)].
The moments cant only slightly: to first order in $J_\perp/J_z$ the $\csa$ and $\bb$ spins acquire $\langle S^x\rangle\approx qJ_\perp/J_z$ with $q\approx0.494$, a tilt toward the field of about $2.6^\circ$ at $J_\perp=0.05J_z$ in exact diagonalization [Fig.~\ref{fig:beyond}(b)]. The gap above the six states decreases smoothly from its first-order value without closing in the range computed [Fig.~\ref{fig:beyond}(c)]. On the accessible clusters the exact point thus continues smoothly into the full model.

\emph{A second interference line.}---%
The cancellation is not tied to the zero-field manifold. A longitudinal field $-h\sum_iS^z_i$ favors up spins, and at $h=3J_z$ the low-energy configurations are those in which no two down spins are adjacent, the hard-hexagon constraint familiar from Rydberg blockade. To first order, $H_1=\Gamma A+J_\perp B+\mu N_\downarrow$ with $\mu=h-3J_z$, flips and exchanges again being allowed only within this manifold~\cite{SM}.
Consider a state in which the spins of one sublattice $f$ are each in $\alpha\ket\uparrow+\beta\ket\downarrow$ and the other two sublattices are up. Turning a frozen spin down requires its three $f$ neighbors to be up; as at zero field, the resulting configuration is reached by one flip and also by an exchange with a down $f$ neighbor. The two cancel when $\beta/\alpha=\Gamma/(3J_\perp)$. Here the interference fixes the weights of the wave function itself rather than the couplings; requiring in addition that the free spins be stationary under their own flips and the longitudinal field $\mu$ then gives directly
\begin{equation}
\mu=\frac32J_\perp-\frac{\Gamma^2}{6J_\perp}.
\label{eq:satline}
\end{equation}
Along this line the three states $\Psi_f$ ($f=\csa,\bb,\cc$) are exact ground states of $H_1$ with energy $-N\Gamma^2/(18J_\perp)$ and span its entire ground space [Fig.~\ref{fig:beyond}(d)]. The proof follows the same pattern and is shorter, because a set of down spins that meets every triangle with no two of them adjacent must be a full sublattice~\cite{SM}.
A line appears because only up spins are frozen here. At zero field the frozen up and down sublattices would require $\beta/\alpha=\Gamma/(3J_\perp)$ and $\alpha/\beta=\Gamma/(3J_\perp)$ at once, which leaves only the point $\alpha=\beta$, $\Gamma=3J_\perp$. The line passes through $\Gamma=3J_\perp$ at $\mu=0$; as $\Gamma\to0$ it ends at $h=3J_z+\frac32J_\perp$, the saturation field of the XXZ model, where the three states merge into the fully polarized state.
These statements concern $H_1$. In the full model the $\Psi_f$ are not exact eigenstates and the line is not a factorization surface, but along this line exact diagonalization agrees with second-order perturbation theory~\cite{SM}.

\emph{Discussion.}---%
The strong-Ising triangular antiferromagnet at $\Gamma=3J_\perp$ meets the three OBI conditions: the cancellation makes the PD states exact eigenstates; it is local, so the projected Hamiltonian is frustration free; and no other state satisfies all the cancellation conditions, so the ground space is a single orbit of three-sublattice symmetry breaking. The selection is decided by a gauge-invariant phase rather than by an energy; the same matrix elements with the opposite relative sign no longer select the PD states.
The ingredients of the mechanism are generic: a constrained manifold without potential energy; two kinds of quantum moves whose amplitudes have opposite signs and reach the same target configurations; and a lattice count that fixes their ratio, here one flip against three exchanges. The two amplitudes then cancel at $\Gamma=kJ_\perp$; in this model $k=3$, as it is for the line near saturation. On other lattices with an extensively degenerate Ising manifold, this count predicts where to look: on the kagome lattice, for example, a state with a free sublattice has $k=2$, so the interference point lies at $\Gamma=2J_\perp$, provided no other process affects the flips and exchanges. Whether such a point is frustration free and whether its ground state is unique can then be decided by the same local and global analysis.
Known exact ground states of frustrated magnets are usually either products of singlets, as in the Majumdar--Ghosh and Shastry--Sutherland models~\cite{MajumdarGhosh1969,ShastrySutherland1981}, or macroscopically degenerate frustration-free ground spaces, as at Rokhsar--Kivelson points and in kagome triangle models~\cite{RK1988,Changlani2018,PalleBenton2021}. Here the exact ground space is that of a conventional magnetic order, and it is selected by a phase.
Easy-axis Co-based triangular antiferromagnets offer a route to a realization. K$_2$Co(SeO$_3$)$_2$ has $J_\perp/J_z\approx0.07$~\cite{Chen2026}, within the strong-Ising range covered by Fig.~\ref{fig:beyond}; a magnetic field perpendicular to the Ising axis can supply $\Gamma$, and the interference condition corresponds to $\Gamma\approx0.6$~meV. Transverse-field neutron scattering has already been carried out on the less anisotropic Na$_2$BaCo(PO$_4$)$_2$~\cite{Woodland2025}. Whether the other couplings in real materials preserve the cancellation remains to be tested.
Several questions remain open. Whether the gap $\Delta_6$ stays open in the thermodynamic limit, at $\theta^\ast$ or along the path to the pure transverse-field limit, is not known. Because the Hamiltonian at $\theta^\ast$ is frustration free, finite-size criteria that bound the gap of the infinite system by the gaps of finite patches~\cite{Knabe1988,GossetMozgunov2016,LemmMozgunov2019} offer a route to a proof. Whether higher-order corrections select among the six states, and how the exact point connects to the phases of the full model on larger systems, also remain to be studied. These questions are hard for quantum Monte Carlo, for a reason tied to the mechanism itself: the loop product that permits the cancellation is positive, so no choice of signs in the configuration basis removes the sign problem of $H_1$.

\emph{Data availability.}---The code, the local and global certificates, and all data supporting this study are openly available in Zenodo at \href{https://doi.org/10.5281/zenodo.23874083}{doi:10.5281/zenodo.23874083}. A single script regenerates every certificate and number quoted in the Letter and the Supplemental Material~\cite{SM}.

\end{document}